\documentclass[sigconf,nonacm,natbib=true]{acmart}

\usepackage{booktabs}
\usepackage{graphicx}
\usepackage{multirow}
\usepackage{bm}
\usepackage{tikz}
\usetikzlibrary{arrows.meta,positioning,fit,backgrounds}
\usepackage{pgfplots}
\usepgfplotslibrary{groupplots}
\pgfplotsset{compat=1.18}
\definecolor{ourscolor}{HTML}{257DE0}
\definecolor{tablecolor}{HTML}{F47230}
\pgfplotsset{
  paperplot/.style={axis line style={draw=none}, tick style={draw=none}, major grid style={black!10, line width=0.3pt},
    tick label style={font=\scriptsize}, label style={font=\scriptsize}, title style={font=\small, yshift=-1.5ex}},
  tabledot/.style={only marks, mark=o, mark size=1.4pt, draw=tablecolor, line width=0.6pt},
  oursdot/.style={only marks, mark=*, mark size=1.4pt, draw=white, fill=ourscolor, line width=0.3pt},
  tablebar/.style={xbar, bar width=3pt, bar shift=2pt, draw=none, fill=tablecolor},
  oursbar/.style={xbar, bar width=3pt, bar shift=-2pt, draw=none, fill=ourscolor}}
\tikzset{key/.style={font=\scriptsize, anchor=west, inner sep=1pt}}
\newcommand{\tablemean}[3]{\draw[tablecolor, line width=1.4pt] (#1-0.15,#2) -- (#1+0.15,#2);}
\newcommand{\oursmean}[3]{\draw[ourscolor!75!black, line width=1.4pt] (#1-0.15,#2) -- (#1+0.15,#2); \node[font=\tiny, anchor=west, inner sep=1pt] at (#1+0.14,#2) {#3};}
\newcommand{\barnumber}[3]{\node[font=\tiny, anchor=west, inner sep=1.5pt] at (#1,#2) {#3};}

\newcommand{\ours}{BADGER}
\newcommand{\tabinput}[1]{\csname @@input\endcsname #1 }
\newsavebox{\fillbox}
\newlength{\fillsep}
\newlength{\fillone}
\newlength{\filltwo}
\newcommand{\fillstep}[2]{
  \setlength{\tabcolsep}{\fillsep}\sbox{\fillbox}{\begin{tabular}{#1}#2\end{tabular}}\setlength{\fillone}{\wd\fillbox}%
  \setlength{\tabcolsep}{\dimexpr\fillsep+1pt\relax}\sbox{\fillbox}{\begin{tabular}{#1}#2\end{tabular}}\setlength{\filltwo}{\wd\fillbox}%
  \setlength{\fillsep}{\dimexpr\fillsep + 1pt * \dimexpr\linewidth-\fillone\relax / \dimexpr\filltwo-\fillone\relax\relax}}
\NewDocumentEnvironment{filltab}{m +b}{%
  \setlength{\fillsep}{3pt}\fillstep{#1}{#2}\fillstep{#1}{#2}\fillstep{#1}{#2}%
  \setlength{\tabcolsep}{\fillsep}\begin{tabular}{#1}#2\end{tabular}}{}
\newcommand{\A}{\mathcal{A}}
\newcommand{\I}{\mathcal{I}}

\newcommand{\E}{\mathbb{E}}
\newcommand{\KL}{\mathrm{KL}}

\renewcommand\footnotetextcopyrightpermission[1]{}
\begin{document}

\title[Blocking Is Not Enough]{Blocking Is Not Enough: Real-Time Item Filtering for Generative Recommendation}

\author{Jie Li}
\orcid{0000-0001-6898-5086}
\affiliation{%
  \institution{Independent Researcher}
  \city{Melbourne}
  \country{Australia}
}
\email{hey.jieli@gmail.com}

\author{Dudu Luo}
\orcid{0000-0002-0547-7516}
\affiliation{%
  \department{School of Business, Law, Humanities and Pathways}
  \institution{University of Southern Queensland}
  \country{Australia}
}
\email{dudu.luo@unisq.edu.au}

\author{Jiayang Niu}
\orcid{0009-0003-7432-8156}
\affiliation{%
  \department{School of Computing Technologies}
  \institution{RMIT University}
  \city{Melbourne}
  \country{Australia}
}
\email{s4068570@student.rmit.edu.au}

\author{Ke Deng}
\orcid{0000-0002-1008-2498}
\affiliation{%
  \department{School of Computing Technologies}
  \institution{RMIT University}
  \city{Melbourne}
  \country{Australia}
}
\email{ke.deng@rmit.edu.au}

\author{Yongli Ren}
\orcid{0000-0002-3137-9653}
\affiliation{%
  \department{School of Computing Technologies}
  \institution{RMIT University}
  \city{Melbourne}
  \country{Australia}
}
\email{yongli.ren@rmit.edu.au}

\begin{abstract}
A generative recommender writes the semantic ID of the next item digit by digit with beam search. In production, items
sell out, close or leave the catalog at any moment, and the list must not contain them. Deployed systems block the
branches that hold no available item, but a surviving branch keeps the probability of its unavailable items, so the
beam is spent on the wrong branches and good items are lost. We first show that a simple table repairs most of this loss
without any training. It stores how often each item was purchased, and during the search the score of a branch is
multiplied by the share of its best \emph{available} item. With 90\% of the items unavailable, the table raises the
Recall@10 of six generative recommenders by 10--23\% on average and brings TIGER to 98\% of what a near-exhaustive search
reaches. One table serves all users, however, and in existing codebooks the items of a group are wanted by different users,
so the model still has to write every digit. We therefore propose \ours, which builds a codebook \emph{for} the table: items
share a group only when the same users want them. A second head on the frozen encoder of the deployed model writes the first
two digits of the new IDs, and the last digit is read from the table. Any filter is applied without retraining, and unfiltered
traffic is still served by the original head. On three catalogs with more than 100k items and these six backbones, \ours{}
has a higher Recall@10 than blocking in all 90 settings (79 significant), by 8--21\% on average without a filter and by
17--33\% when 90\% of the items are unavailable. It needs 21 decoder positions instead of 41 to 101, and it remains better in
86 settings when blocking gets a beam 2.5 times as wide. On a seventh backbone, whose two decoders lose almost nothing under
blocking, the method does not help.
\end{abstract}


\maketitle
\renewcommand{\shortauthors}{Li et al.}

\section{Introduction}
\label{sec:intro}

Generative recommendation represents every item by a short sequence of discrete digits, its \emph{semantic ID}, and
trains a model to write the semantic ID of the next item~\cite{rajput2023tiger,deng2025onerec}. The digits form a tree
whose leaves are the items, and beam search over this tree returns the recommendation list. The approach now serves
video, advertising, e-commerce and local-commerce
traffic~\cite{static2026,grace2026,routingtrie2026,legit2026,localsupply2026}.

In production the set of items that may be shown changes from one request to the next. A product sells out, a restaurant
closes for the night, a price range is selected, an item is taken down without notice. The model was trained before any
of this happened. Deployed systems handle such filters by \emph{blocking}: a branch of the tree is removed when no
available item is left below it, and every other branch keeps its
score~\cite{static2026,grace2026,routingtrie2026,legit2026,localsupply2026}.

Blocking returns only available items, but it does not return the right ones. The score of a branch is the sum of the
probabilities of \emph{all} items below it, including the unavailable ones. A branch whose best seller has just sold out
still looks attractive and occupies a slot of the beam, while a branch with a good available item is dropped and cannot
come back. On Amazon Sports with 90\% of the items unavailable, a beam of 20 with blocking reaches a Recall@10 of 7.00\%,
although the same model reaches 9.79\% under the same filter when the search is almost exhaustive (\S\ref{sec:main}).

\paragraph{A table inside the search repairs most of the loss.} A branch should know, while it is being scored, which items
below it are still available. Asking the model is too expensive: the exact answer needs about 42,000 decoder positions per
user on Amazon Sports. We use a table instead. It stores one number per item, the number of its purchases in the training
data, which gives the share of every item in its branch. The score of a branch is then its probability times the share of
its best available item. A filter only decides which entries are read, so nothing has to be retrained or recomputed when
items disappear. On the existing IDs of a deployed TIGER this raises Recall@10 at 90\% takedown by 28--38\% on three
datasets and reaches 98\% of the near-exhaustive search.

\paragraph{What one table cannot do on existing IDs.} The table holds one share for all users, but shares differ between
users. Table~\ref{tab:example} shows a real group of a codebook built from item text. It holds two emergency blankets with
similar descriptions. The table says that the first blanket receives 78\% of the group. For two of the three users it
receives 1--2\%, and for the third almost 100\%. No shared number can serve all three. Most users are like the third: among the 300 users who
want this group most, 228 give the first blanket more than 95\%, but 33 prefer the second. This has two consequences. The last digit
still has to be written by the model, at 61 decoder positions for a beam of 20. And the table can at best bring the
search to the limit of the existing model, not beyond it. For TIGER it is already close to this limit. A new codebook is
therefore not needed to repair the search, but to save the last digit and to go beyond the limit.

\begin{table}[t]
  \caption{A real group of a text codebook (Amazon Sports). ``Table'' is the share of the purchases. The last columns
  show the share that the deployed model gives to three users who are interested in the group.}
  \label{tab:example}
  \small
  \begin{filltab}{lrrrr}
    \toprule
    Item & Table & User 1 & User 2 & User 3 \\
    \midrule
    Mylar Men's Emergency Blankets & 78\% & 2\% & 1\% & 100\% \\
    Swiss Safe Emergency Blankets & 21\% & 98\% & 99\% & 0\% \\
    Stansport Emergency Tent & 1\% & 0\% & 0\% & 0\% \\
    \bottomrule
  \end{filltab}
\end{table}

\paragraph{Our approach.} Existing codebooks group items that have similar text or similar embeddings. Nothing in this
objective asks that the shares inside a group be the same for all users. We turn the argument around and build the
codebook \emph{for} the table. We show that the smallest possible error of a shared table equals the information about
the user that is left inside the groups (Proposition~\ref{prop:table}), and we merge items into groups so that this
quantity stays small on the predictions of the deployed model. In the resulting codebook the two blankets are in different
groups, and the choice between them is made by the model rather than by the table.

We call the method \ours, for \textbf{B}locking-\textbf{A}ware \textbf{D}igits for \textbf{GE}nerative
\textbf{R}ecommendation. Its digits are chosen with unavailable items in mind: the items of a group appeal to the same users,
so when one of them is gone, one table can name the replacement for everybody. The method has three parts.
\begin{itemize}
  \item \textbf{A purchase table used inside the search.} For any filter it gives the score of the best available item
  below a branch, without a change to the model. It also works on existing IDs.
  \item \textbf{A codebook made for this table.} Items share a group only when the same users want them. The choice inside a
  group then hardly depends on the user, so the last digit is read from the table and is never decoded.
  \item \textbf{A second head on the deployed model.} The encoder is frozen. A new decoder writes the first two digits of
  the new IDs from the encoder's states. Unfiltered requests can still be served by the original head, whose output does
  not change.
\end{itemize}

\paragraph{Results.} We attach \ours{} to seven generative recommenders on Amazon Sports, Yelp and Amazon Toys and test
random takedowns, sell-outs of the most popular items, price ranges and closed businesses. No filter is seen in training. On
six backbones with one decoder, \ours{} has a higher Recall@10 than blocking in all 90 settings (79 significant) and than
the table on the existing IDs in 87 (69 significant). On average over the six backbones the gain over blocking is 8--21\%
without a filter, 11--23\% at 50\% takedown and 17--33\% at 90\%. The gain without a filter comes from better predictions, and what is
added at high takedown rates comes from the repaired search. Under six harsher filters, such as a sell-out of the top
20\% or a page of new arrivals, its Recall@50 is higher than that of blocking in 71 of 72 settings (55 significant). How much blocking loses
depends on the filter: a lot after a sell-out, little when only nearby businesses may be shown. With TIGER, the search needs 21 instead of
61 decoder positions and is 1.4--1.9 times faster at beam 20. Blocking with beam 50 has about the same Recall@10 as the table
with beam 20, and \ours{} with beam 20 is still better than it in 86 of the 90 settings (67 significant). In the same second head, the new codebook is better than a text
codebook by 7--13\% when both read the last digit from a table, and it is at least as good when the text codebook writes
the last digit at twice the decoder positions. On the five other backbones, the same second head trained on the existing IDs
gains nothing on average, and our IDs raise its Recall@10 in 46 of 50 settings (35 significant). We also extend Item-Supported
Decoding~\cite{wang2026isd}, the closest method, to filters. It uses a second ranking for each user. With a ranking from purchase statistics it is better than \ours{} for 10 items on Toys and after
a sell-out on Sports and about level on Yelp, and for 50 items \ours{} is better in 70 of 90 settings (63 significant). With SASRec, a separately
trained sequential recommender, it is better than \ours{} in most settings, and so is SASRec alone. The two methods can be combined: inside
our search, ISD has a higher Recall@50 than on the existing IDs in all 90 settings with the statistics and in 84 with SASRec (\S\ref{sec:isd}).

The method has limits, and we report them. On a seventh backbone, EAGER, two decoders with different codebooks leave almost
nothing to repair. There \ours{} does not differ significantly from blocking in 11 of 15 settings. It is better in two settings on Yelp and
3--4\% worse at 90\% takedown on Sports and Toys. On catalogs of
series, in which every reader needs a different next volume, the items of a group cannot share one table
(\S\ref{sec:limits}).

\paragraph{Contributions.}
\begin{itemize}
  \item We show how blocking loses recall under real-time filters, and that a table of purchase shares inside the search
  repairs most of the loss for any filter, on existing IDs and without training.
  \item We prove that filtered search with a shared table is exact when shares do not depend on the user, and that its
  error is otherwise governed by the information about the user that remains inside the groups.
  \item We propose the first codebook, to our knowledge, that is designed so that any item filter can be applied during
  the search, and a second head that adds it to a deployed generative recommender without a change to the existing model.
  \item We evaluate the method on seven backbones and three datasets under random and realistic filters, compare it with
  item-supported and certified decoding, separate what the table, the codebook and the head contribute, and show where the method does not help.
\end{itemize}

\section{Problem}
\label{sec:problem}

\paragraph{Generative recommendation.} Let $\I$ be the catalog. Every item $i$ has a unique semantic ID
$(c_1(i),\dots,c_L(i))$. The IDs form a tree. A node $n$ of the tree is a prefix, and we write $i \in n$ when item $i$
lies below it. For a user with history $u$, the model writes the digits one after another, so that
\begin{equation}
  P(i \mid u) = \prod_{t=1}^{L} P\bigl(c_t(i) \mid c_{<t}(i), u\bigr), \qquad P(n \mid u) = \sum_{i \in n} P(i \mid u).
\end{equation}
At every digit, beam search compares the extensions of all kept prefixes and keeps the $B$ prefixes with the largest
$P(n \mid u)$. A prefix that is dropped cannot come back.

\paragraph{Filters.} A request comes with a set $\A \subseteq \I$ of available items. The set is known only when the
request arrives, and it can be any subset of the catalog. The correct list contains the $K$ items of $\A$ with the
largest $P(i \mid u)$.

\paragraph{Blocking.} The simplest solution deletes unavailable items from the finished list and returns fewer than $K$
items. Deployed systems do better. They remove a prefix during the search when $n \cap \A = \emptyset$ and rank the others by
$P(n \mid u)$~\cite{static2026,grace2026,routingtrie2026,legit2026}. The systems differ in how fast they test
$n \cap \A = \emptyset$, not in the ranking. The score still contains $\sum_{i \in n \setminus \A} P(i \mid u)$, the
probability of items that cannot be shown. A prefix of which 99\% is gone competes with its full old score.

\paragraph{Why not search wider or score everything?} With a very large beam, blocking also finds the right items. The
cost of a decoder grows with the beam, and industrial catalogs are too large to score every item, which is the reason for
beam search in the first place. We therefore compare methods at the same small beam, and we also test blocking with a wider
one (\S\ref{sec:main}).

\paragraph{How we measure the loss.} We report Recall and NDCG on the real next purchase. Recall under different filters
cannot be compared directly. When many items are unavailable there are fewer competitors, and recall goes \emph{up}. We
therefore compare methods only under the same filter. For the deployed model we also report its \emph{limit}, the recall of
a near-exhaustive search with the same model under the same filter. The distance to the limit is what the search has
lost. A second head can exceed the limit because it is a different predictor.

\section{Searching with a Shared Table}
\label{sec:analysis}

\paragraph{The table.} Let $m(i) > 0$ be a weight of item $i$ that does not depend on the user. We use the number of its
purchases in the training data. The share of item $i$ in a node $n$ is
\begin{equation}
  s_n(i) = \frac{m(i)}{\sum_{j \in n} m(j)}, \qquad i \in n .
  \label{eq:share}
\end{equation}
One number per item is stored, and the shares at every level follow by normalization. The estimate
\begin{equation}
  \hat P_n(i \mid u) = P(n \mid u)\, s_n(i)
  \label{eq:estimate}
\end{equation}
combines what the model says about the user with what the table says about the item. The table knows nothing about the
filter. A filter only decides which items $i \in \A$ are looked up, so the same table serves every filter, including one
that never occurred before.

\paragraph{Use on existing IDs.} Beam search ranks a prefix by $\max_{i \in n \cap \A} \hat P_n(i \mid u)$ instead of $P(n
\mid u)$, and the model still writes every digit. We call this method \emph{Table}. It needs no training, and it is the
second baseline in our experiments. Supporting a prefix by its best item has been proposed for unfiltered search, with a ranking that is
computed for each user~\cite{wang2026isd}.

\paragraph{The search is exact if shares do not depend on the user.} Consider IDs with a class, a group and an item digit.
The search ranks all available items by $\hat P_c(i \mid u)$, where $c$ is the class of $i$, and keeps the $B$ classes that
hold the most of the $K$ best items. It then ranks the available items of the kept classes by $\hat P_g(i \mid u)$, where
$g$ is the group of $i$, and returns the best $K$. The item digit is not decoded.

\begin{proposition}
\label{prop:exact}
Let $B \ge K$. Suppose that for every available item and for $n \in \{c(i), g(i)\}$,
$\lvert \log P(i \mid n, u) - \log s_n(i) \rvert \le \varepsilon$. Then the $j$-th returned item has probability at least
$e^{-4\varepsilon} p^*_j$, where $p^*_j$ is the $j$-th largest probability of an available item. If $\varepsilon = 0$, the
search returns the correct list for every filter $\A$.
\end{proposition}

The proof is in Appendix~\ref{app:proofs}. The result contains no assumption about the filter. What matters is only how
well the shares are known, and this depends on the codebook.

\paragraph{The error of the best table is set by the groups.} Let $U$ and $I$ be a random user and that user's next item
under the model, and let $G = g(I)$ be the group of the item.

\begin{proposition}
\label{prop:table}
For any table $t(\cdot \mid g)$ of shares inside the groups,
\begin{multline}
  \E_U\, \KL\bigl(P(I \mid U)\,\|\,P(G \mid U)\,t(I \mid G)\bigr) \\
  = I(U; I \mid G) + \E_G\, \KL\bigl(P(I \mid G)\,\|\,t(I \mid G)\bigr).
\end{multline}
The best table is the average share $P(i \mid g)$ under the model, and its error is $I(U; I \mid G)$.
\end{proposition}

The first term does not depend on the table. It is the information about the user that is needed to choose \emph{inside} a
group, and no shared table can recover it. It can only be reduced by a different grouping. The factorization $P(g \mid
u)\,t(i \mid g)$ is that of class-based language models~\cite{brown1992class}, and the identity behind the proposition is
known from information-theoretic clustering~\cite{dhillon2003divisive}. What is new is its use: it tells us which codebook
makes a generative recommender easy to filter. The second term is the price of a table that is not the model's own average.
Purchase counts pay it, but they need no run of the model, and they are at least as good on real purchases
(\S\ref{sec:codebook-exp}).

\begin{table}[t]
  \caption{How much of the user's choice is left inside the groups, measured on the deployed TIGER before any second head is
  trained, on 3,000 users who were not used to build the groups. ``Overlap'': share of the model's exact ten best items that
  the two-digit search with a purchase table returns when the group probabilities are exact, beam 20.}
  \label{tab:info}
  \small
  \begin{filltab}{llrrr}
    \toprule
    & Codebook & Sports & Yelp & Toys \\
    \midrule
    \multirow{2}{*}{$I(U; I \mid G)$, nats} & Text & 0.107 & 0.103 & 0.133 \\
     & \ours & \textbf{0.007} & \textbf{0.013} & \textbf{0.008} \\
    \midrule
    \multirow{2}{*}{Overlap, no filter} & Text & 74\% & 71\% & 67\% \\
     & \ours & \textbf{94\%} & \textbf{89\%} & \textbf{93\%} \\
    \midrule
    \multirow{2}{*}{Overlap, hot items gone} & Text & 45\% & 47\% & 43\% \\
     & \ours & \textbf{76\%} & \textbf{66\%} & \textbf{80\%} \\
    \bottomrule
  \end{filltab}
\end{table}

\paragraph{Existing codebooks leave the user inside the groups.} Table~\ref{tab:info} compares the first two digits of a text
codebook with those of our codebook (\S\ref{sec:codebook}). The user information inside the groups is 8 to 17 times smaller
with ours. If the last digit is read from the table, the text codebook returns 67--74\% of the items that the model itself
ranks highest, and ours 89--94\%. The difference is larger when the most popular items are sold out, because then the table
has to name a replacement.

\section{Method}
\label{sec:method}

\begin{figure*}[t]
  \centering
  \begin{tikzpicture}[
    font=\small, >={Stealth[length=2mm]},
    box/.style={draw, rounded corners=2pt, minimum height=8mm, inner sep=5pt, align=center},
    frozen/.style={box, fill=black!8}, new/.style={box, fill=blue!10, draw=blue!60!black},
    data/.style={align=center, inner sep=3pt}]
    \node[data] (h) {user history\\(existing IDs)};
    \node[frozen, right=7mm of h] (enc) {deployed encoder\\(frozen)};
    \node[frozen, above right=1mm and 12mm of enc] (old) {existing head};
    \node[data, right=9mm of old] (oldout) {existing IDs, unfiltered requests (output unchanged)};
    \node[new, below right=1mm and 12mm of enc] (head) {second head\\writes class, group};
    \node[data, right=7mm of head] (pg) {$P(c \mid u)$\\$P(g \mid u)$};
    \node[new, right=7mm of pg] (score) {score of an item\\$P(g \mid u)\, s_g(i)$, only $i \in \A$};
    \node[data, right=7mm of score] (out) {list of $K$\\available items};
    \node[new, below=6mm of score] (tab) {share table $s(i)$\\from purchase counts};
    \node[data, left=9mm of tab] (filter) {filter $\A$ of this request\\(stock, price, hours, takedown)};
    \draw[->] (h) -- (enc);
    \draw[->] (enc.east) -- ++(5mm,0) |- (old.west);
    \draw[->] (enc.east) -- ++(5mm,0) |- (head.west);
    \draw[->] (old) -- (oldout); \draw[->] (head) -- (pg); \draw[->] (pg) -- (score);
    \draw[->] (score) -- (out); \draw[->] (tab) -- (score); \draw[->] (filter) -- (tab);
  \end{tikzpicture}
  \caption{\ours{} on a deployed generative recommender. Gray parts exist already and are not changed. Blue parts are new.
  The second head writes the class and the group of our codebook. The item inside the group is chosen by the share table,
  which is read only at the available items.}
  \Description{Flow chart. The history of a user enters the frozen encoder of the deployed model. Its states go to two decoders. The original
  head writes the existing IDs and serves unfiltered requests. The new second head writes the class and the group of the new IDs. A table of
  purchase counts receives the filter of the request and is read only at the available items. The probabilities of the second head and the
  shares from the table are multiplied and give the list of recommended items.}
  \label{fig:overview}
\end{figure*}
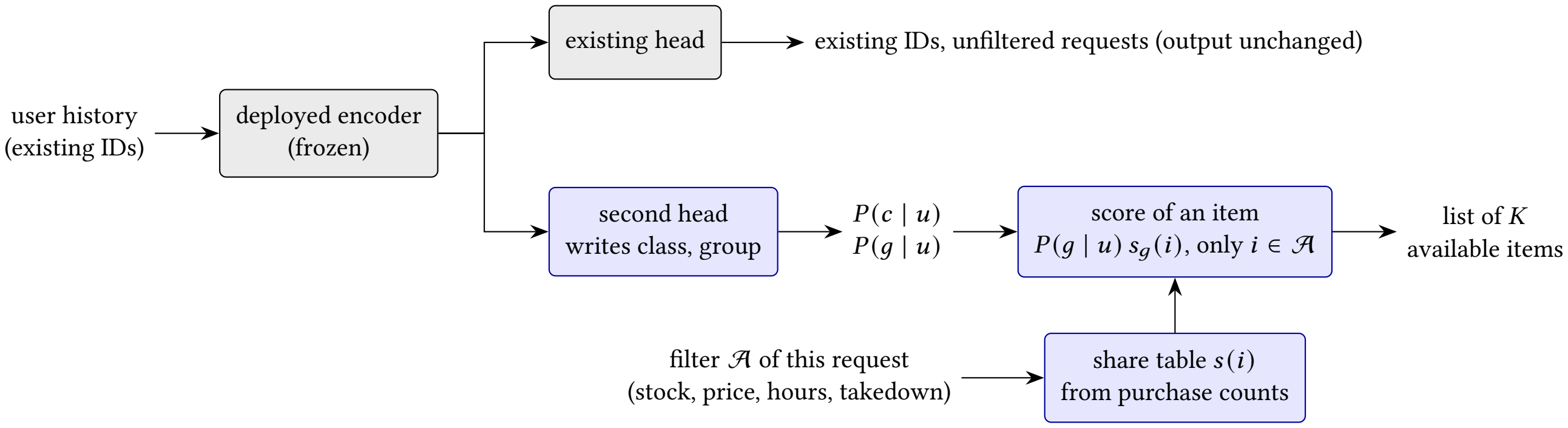

The input is a deployed generative recommender, which we call the \emph{backbone}. We build a new codebook from its
predictions (\S\ref{sec:codebook}), train a second head that writes the first two digits of the new IDs
(\S\ref{sec:head}), and search with the table (\S\ref{sec:search}). Figure~\ref{fig:overview} gives the overview.

\subsection{A Codebook Made for the Table}
\label{sec:codebook}

\paragraph{Objective.} Proposition~\ref{prop:table} says that the groups should have a small $I(U; I \mid G)$. Because $G$
is a function of $I$, this quantity can be written as a clustering cost over items:
\begin{equation}
  I(U; I \mid G) = \sum_{i \in \I} P(i)\, \KL\bigl(P(U \mid i)\,\|\,P(U \mid g(i))\bigr).
  \label{eq:objective}
\end{equation}
Here $P(U \mid i)$ describes \emph{who} wants item $i$. Two items may share a group when the same users want them. Whether
one of them is wanted ten times more often does not matter, because this is what the table records. This is the difference
to a codebook built from item similarity: the two blankets of Table~\ref{tab:example} are similar items that are wanted
by different users.

\paragraph{One merge tree.} We run the backbone on 10,000 histories and store $P(i \mid u)$ for all items. The users of these
histories are not among the test users. Every backbone gets its own codebook from its own predictions. We start with
single items and repeatedly merge the two clusters whose union increases Eq.~\eqref{eq:objective} the least. This is the
greedy scheme of class-based language models~\cite{brown1992class} and of the agglomerative information
bottleneck~\cite{slonim1999aib}. To make it fast on a large catalog, two clusters can be merged only if they are connected in
the graph that links every item to its 20 nearest neighbors, where the similarity of two items is the Bhattacharyya
coefficient of their $P(U \mid i)$. The result is one tree over the whole catalog. It is built in less than a minute on one
GPU for 109,340 to 162,035 items.

\paragraph{Two cuts, two rules.} Every cut of the tree is a grouping, and two cuts are nested by construction. The coarse
cut gives the first digit, the \emph{class}. The fine cut gives the second digit, the \emph{group}. We do not tune their
sizes on recall.
\begin{itemize}
  \item \textbf{Groups:} the smallest number of groups that keeps 99.5\% of the information $I(U; I)$. More groups would
  leave more work to the head, and fewer groups would leave more of the user to the table.
  \item \textbf{Classes:} the largest number of classes for which a beam of 20 still reaches 99.5\% of the model's exact ten
  best items, measured on 3,000 histories that were not used for the tree. With more classes the first step of the search
  would lose items.
\end{itemize}
The sizes therefore follow from the backbone and the catalog. They range from 53 to 357 classes and from 4,978 to 131,341
groups (Appendix~\ref{app:details}). Items in a group are numbered by popularity. This third digit only makes the ID unique.

\paragraph{Names of the groups.} The tree leaves the numbers of the groups inside a class arbitrary, but the head shares
its parameters across classes. TIGER avoids hierarchical $k$-means for this reason, since a digit then loses its meaning from
one cluster to the next~\cite{rajput2023tiger}. We number the groups so that the same second digit stands for a similar
deviation from the class average in every class. We alternate between shared prototypes and an optimal one-to-one
assignment in each class. The item vectors for this step are those that the backbone already has. Groups and table do not
change.

\subsection{A Second Head on the Frozen Backbone}
\label{sec:head}

The encoder of the backbone reads the history in the existing IDs, as before, and is not updated. A new decoder with the
same architecture reads the encoder states and writes the class and the group of the next item. It is trained on the same
purchases as the backbone with the usual cross-entropy on these two digits, and it starts from the weights of the existing
decoder where the shapes agree. No filter is used in training, and the predictions of the backbone are not used as training
targets. They are used only to form the groups.

This design has two consequences. The original head gives bit-identical output, so unfiltered traffic is not affected and
the new head can be introduced step by step. The cost of storage and training is that of one small decoder (1.7--2.4M
parameters for TIGER) instead of a new model.

\paragraph{The table.} The weights $m(i)$ in Eq.~\eqref{eq:share} are the purchase counts of the training data plus 0.1, so
that unsold items keep a small share. The table is the same for every backbone and every codebook. It can be updated from the
purchase log without the model.

\subsection{Filtered Search}
\label{sec:search}

For a request with history $u$ and available items $\A$:
\begin{enumerate}
  \item \textbf{Class.} The head computes $P(c \mid u)$ for all classes. Every available item receives the estimate $P(c(i)
  \mid u)\, s_{c(i)}(i)$. We keep the $B$ classes that hold the most of the $K$ best items. Ties are broken by the best
  item.
  \item \textbf{Group.} For the kept classes the head computes $P(g \mid u) = P(c \mid u)\,P(g \mid c, u)$ for all their
  groups.
  \item \textbf{Item.} Every available item of these classes receives the score $P(g(i) \mid u)\, s_{g(i)}(i)$. The $K$
  items with the best scores are returned. The last digit is not decoded.
\end{enumerate}
The search evaluates $1 + B$ decoder positions. A beam search that writes all digits of an $L$-digit ID evaluates
$1 + (L-1)B$, so at $B=20$ the numbers are 21 for \ours{} and 61 for a four-digit backbone. The table look-up is a
maximum over available items and uses no neural network.

\paragraph{What is new and what is not.} Semantic IDs, trie-constrained beam search and the backbones are existing work.
Class-based factorization and information-preserving merging are
classical~\cite{brown1992class,slonim1999aib,dhillon2003divisive}. New are the use of a share table to score branches under
an arbitrary filter, the idea to build semantic IDs \emph{for} this table together with the two rules that size them, the
search that replaces the last digit by the table, and the second head that adds all of this to a deployed model.

\section{Experiments}
\label{sec:experiments}

We ask four questions. How much recall does a filter cost, and what do the table and \ours{} recover (\S\ref{sec:main}, \S\ref{sec:harsh})? What do
the codebook and the head contribute (\S\ref{sec:codebook-exp}), and what does the search cost (\S\ref{sec:cost})? How does \ours{} compare with methods that use a
second recommender (\S\ref{sec:isd})? Where does the method not help (\S\ref{sec:limits}), and can new items be added without training (\S\ref{sec:newitems})?

\subsection{Setup}

\paragraph{Data.} We use the Sports (409,772 users, 156,235 items, 3.5M purchases) and Toys (432,264 users, 162,035 items, 3.9M) categories of Amazon
Reviews 2023~\cite{hou2024amazon23} and the Yelp Open Dataset (268,658 users, 109,340 items, 4.0M)\footnote{\url{https://www.yelp.com/dataset}}. The
last item of each user is the test target and the item before it the validation target. We evaluate the same 20,000 test users for all methods. Histories are cut to
the last 50 items. A fourth dataset, on which the method does not work, is reported in Appendix~\ref{app:comics}.

\paragraph{Backbones.} We use generative recommenders with text codebooks, with behavior codebooks and with both:
TIGER~\cite{rajput2023tiger}, TIGER with item vectors from SASRec~\cite{kang2018sasrec} (TIGER-SAS),
P5-CID~\cite{hua2023}, SEATER~\cite{si2023}, ETEGRec~\cite{liu2024}, LETTER~\cite{wang2024letter} and
EAGER~\cite{wang2024eager}. All are our own implementations in one code base, not the original programs. P5-CID uses the
TIGER network, and EAGER takes its behavior vectors from SASRec instead of DIN. EAGER has two decoders whose scores are
added. We build one codebook from the predictions of each decoder, train two new decoders and add their scores in the same
way. They follow their own training recipe, which had been fixed on validation data. Appendix~\ref{app:details} lists the settings.

\paragraph{Methods.} \emph{Blocking} is the deployed rule: the existing head, with branches removed when they hold no
available item. RoutingTrie~\cite{routingtrie2026} and related systems compute this rule faster but return the same list.
\emph{Table} is the existing head with the purchase table inside the search (\S\ref{sec:analysis}). It is the first part of
our method applied to the existing IDs. \ours{} is the full method. The \emph{limit} of the deployed TIGER is its own head with beam 200 and a table of its own
predictions. In a check on 120 users per setting, this search finds 97--99.5\% of the items found by scoring the whole catalog.

\paragraph{Filters.} \emph{None} is a request without a filter. \emph{50\%} and \emph{90\%} remove each item with this
probability, independently for each request. The item that the user bought is always kept, so all three settings use the
same users. \emph{Hot} removes the 5\% most purchased items for everybody, which models a sell-out. \emph{Price}
(Sports, Toys) keeps the price ranges in which the user has bought before. \emph{Open} (Yelp) keeps businesses that were in
operation at the time of the request, taken as the period between their first and last review in the data. For the last three we evaluate the users whose target is available. Six harsher
filters follow in \S\ref{sec:harsh}. No method is trained on any filter.

\paragraph{Metrics.} We report Recall and NDCG on the real next purchase. Following common practice, we use beam 20 for lists of 5 and 10 items~\cite{zheng2023,liu2024} and beam
50 for lists of 20 and 50 items~\cite{si2023}. Significance is tested with a paired bootstrap over users at 95\%.

\subsection{Recall under Filters}
\label{sec:main}

\begin{figure*}[t]
  \centering
  \begin{tikzpicture}
    \begin{groupplot}[paperplot, ymajorgrids, group style={group size=3 by 2, horizontal sep=4mm, vertical sep=3mm}, width=0.375\textwidth, height=3.9cm,
      xmin=0.4, xmax=5.75, ymin=-18, ymax=88, xtick={1,...,5}, ytick={0,20,40,60,80}, x tick label style={text height=1.5ex, text depth=0.3ex}]
      \input{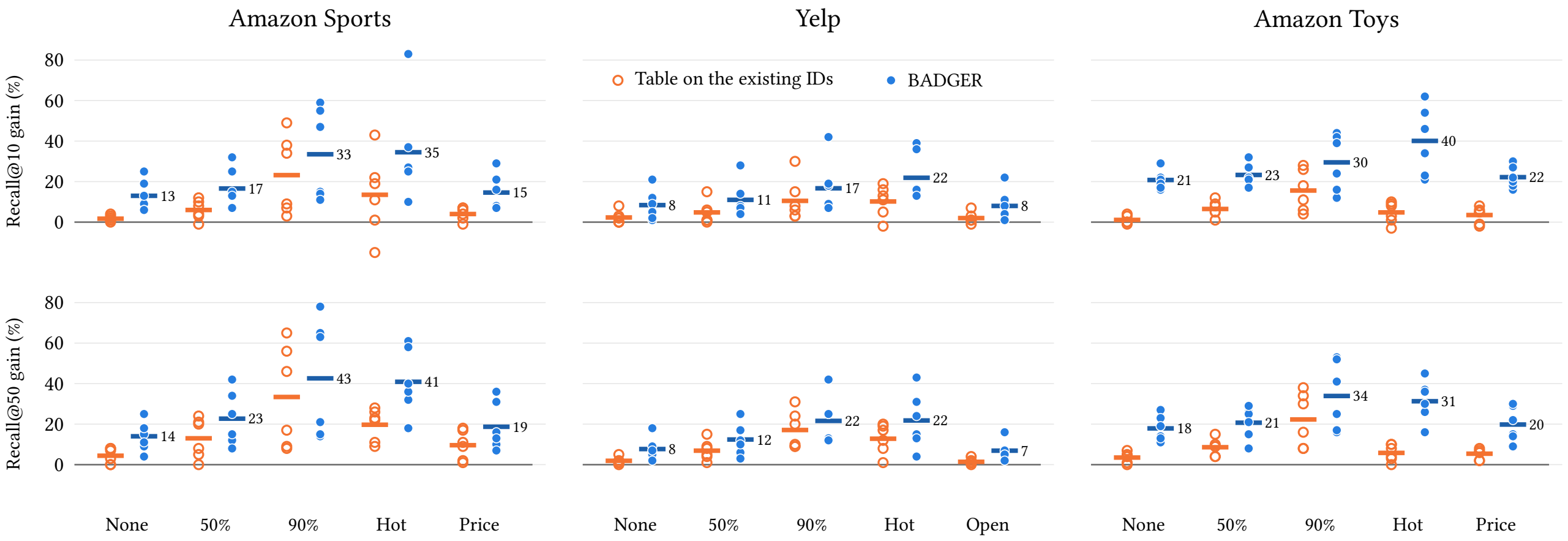}
    \end{groupplot}
  \end{tikzpicture}
  \caption{Gain over blocking under five filters, in Recall@10 with beam 20 (top) and Recall@50 with beam 50 (bottom). Every point is one of the six backbones with one
  decoder. Circles: the purchase table on the existing IDs, without training. Dots: \ours. Lines and numbers: mean.}
  \Description{Three panels for Amazon Sports, Yelp and Amazon Toys. For no filter, 50 and 90 percent takedown, a sell-out of popular items, and price ranges or
  closed businesses, every point of BADGER lies above zero. Its mean gain in Recall@10 is 8 to 21 percent without a filter and 17 to 33 percent at 90 percent takedown.
  In Recall@10, the table alone gains 1 to 2 percent without a filter and 10 to 23 percent at 90 percent takedown. The picture for Recall@50 is the same.}
  \label{fig:gains}
\end{figure*}

\begin{table*}[t]
  \caption{Recall@10 (\%) under filters, beam 20, 20,000 test users. \ours{} is significantly better than both Blocking and
  Table unless it is marked: $b$ and $t$ mean not significantly better than Blocking and than Table, $\downarrow$ means
  significantly worse than at least one of them. Limit: near-exhaustive search with the deployed TIGER. Recall rises with the takedown rate because fewer items compete, so values
  are comparable only within a column.}
  \label{tab:main}
  \footnotesize
  \begin{filltab}{ll rrrrr rrrrr rrrrr}
    \toprule
    & & \multicolumn{5}{c}{Amazon Sports} & \multicolumn{5}{c}{Yelp} & \multicolumn{5}{c}{Amazon Toys} \\
    \cmidrule(lr){3-7}\cmidrule(lr){8-12}\cmidrule(lr){13-17}
    Backbone & Method & None & 50\% & 90\% & Hot & Price & None & 50\% & 90\% & Hot & Open & None & 50\% & 90\% & Hot & Price \\
    \midrule
    \tabinput{tables/r10.tex}
    \bottomrule
  \end{filltab}
\end{table*}

Figure~\ref{fig:gains} shows the main result and Table~\ref{tab:main} the values of Recall@10. On the six backbones with one decoder, \ours{} has a higher Recall@10 than
blocking in all 90 settings (79 significant) and than Table in 87 (69 significant). Over Recall and NDCG at 5, 10, 20 and
50 items, which are 720 settings, it is higher than blocking in 716 and than Table in 705, and it is never significantly
worse than either (Appendix~\ref{app:r50}). EAGER is the exception and is discussed in \S\ref{sec:limits}.

\paragraph{Blocking loses more as more items disappear.} We compare the deployed TIGER with its limit. Without a filter, blocking reaches 91--97\% of the limit. At 50\% takedown it
reaches 86--92\%, and at 90\% only 71--76\%. The model has not become worse. The search spends its beam on branches whose items are gone.

\paragraph{The table repairs most of the loss on the existing IDs.} With the table, the same head reaches 98--100\% of the
limit without a filter and under random takedowns, and at least 94\% in every setting. This needs no training and no run of
the model. The table is therefore useful on its own for a system that cannot train a new head. How much there is to repair
depends on the existing IDs. At 90\% takedown the table improves on blocking by 8--49\% for TIGER, P5-CID and LETTER, and by
3--11\% for SEATER, ETEGRec and TIGER-SAS, whose IDs are built from behavior vectors.

\paragraph{What the new codebook is for.} The table already brings TIGER close to its limit, so a new codebook is not needed to repair this search. It serves two
other purposes. The last digit is read and not decoded, which saves two thirds of the decoder positions. And the second head with the new IDs is the better predictor. It
exceeds the limit of the deployed TIGER significantly in 11 of 15 settings, by 5--10\% at 90\% takedown, which no better search with the existing head could do.
Proposition~\ref{prop:table} explains why the last digit can be read from the table. It does not explain the better predictions, which are an empirical result.
\S\ref{sec:codebook-exp} separates what the additional head and what the IDs contribute to them.

\paragraph{How much of the gain is a repaired search?} Table changes only the search, so its share of the gain of \ours{} over blocking measures the repair. On average over
the six backbones this share is 53--69\% at 90\% takedown, but only 5--27\% without a filter and 16--27\% for price ranges and closed businesses. The rest is better
prediction, which helps with and without a filter. The weakest case is P5-CID on Yelp, where \ours{} is level with Table at 10 items except at 90\% takedown.

\paragraph{Is a wider beam enough?} A simpler repair is to give blocking more beam. With beam 50 instead of 20, its Recall@10 rises by 2--3\% on average without a filter and
by 10--18\% at 90\% takedown. This is about what the table gives at beam 20: Table is higher in 44 of the 90 settings, significantly in 10 and significantly lower in 8. The
table thus reaches the same recall at a lower cost. \ours{} at beam 20 remains better than blocking at beam 50 in 86 of the 90 settings (67 significant, none significantly
lower), by 6--34\% on average over the backbones. With TIGER it needs 21 decoder positions instead of 151, and for 64 requests the search takes 4.7 ms on Sports and 3.2 ms on
Yelp instead of 9.4 and 8.6 ms. For a single request the wider beam costs blocking no additional time on our GPU, but its search still takes about twice as long as
that of \ours{} (4.2 and 2.2 ms). We did not test blocking with a beam above 50, which lists of 50 items would need.

\paragraph{Repeated training.} Table~\ref{tab:main} uses one training run of the second head. For the five backbones other than TIGER we trained it
with two more seeds on Sports and Yelp (TIGER follows in \S\ref{sec:codebook-exp}). The mean Recall@10 of the three runs is higher than that of
blocking in all 50 settings (39 significant) and than that of Table in 47 (34 significant). In Recall@50 it is higher than both in all 50. It is never significantly lower.
The standard deviation between the runs is 0.8\% of the Recall@10 in the median and at most 2.4\%, except after the sell-out, where few targets
are found (at most 9.5\%). The first run is slightly favorable: its mean gain over blocking is 16.2\%, and that of the other two 15.5\% and 15.6\%.

\paragraph{A larger backbone.} Most of our backbones have about 3M parameters. On Yelp we also trained a TIGER of twice the width (12.1M parameters, the same IDs, one run) and repeated
every step with it, without tuning (Appendix~\ref{app:wide}). With blocking, its Recall@10 is 19--35\% higher than that of the smaller TIGER. \ours{} adds another 13--34\%, significant
under all five filters. It is also 3--12\% better than Table (three of five significant). The gains are smaller than with the smaller TIGER, on
average 20\% instead of 30\% over blocking. A larger model does not repair the search: at 90\% takedown, the smaller TIGER with the purchase table has a higher Recall@10
than the larger one with blocking (17.2\% and 15.9\%, significant).

\subsection{Harsher Filters}
\label{sec:harsh}

\begin{figure}[t]
  \centering
  \begin{tikzpicture}
    \begin{groupplot}[paperplot, xmajorgrids, group style={group size=2 by 1, horizontal sep=3mm}, width=0.52\columnwidth, height=5.1cm, xmin=0, xmax=45,
      ymin=0.4, ymax=7.6, y dir=reverse, ytick={1,...,7}, xtick={0,10,20,30,40}]
      \input{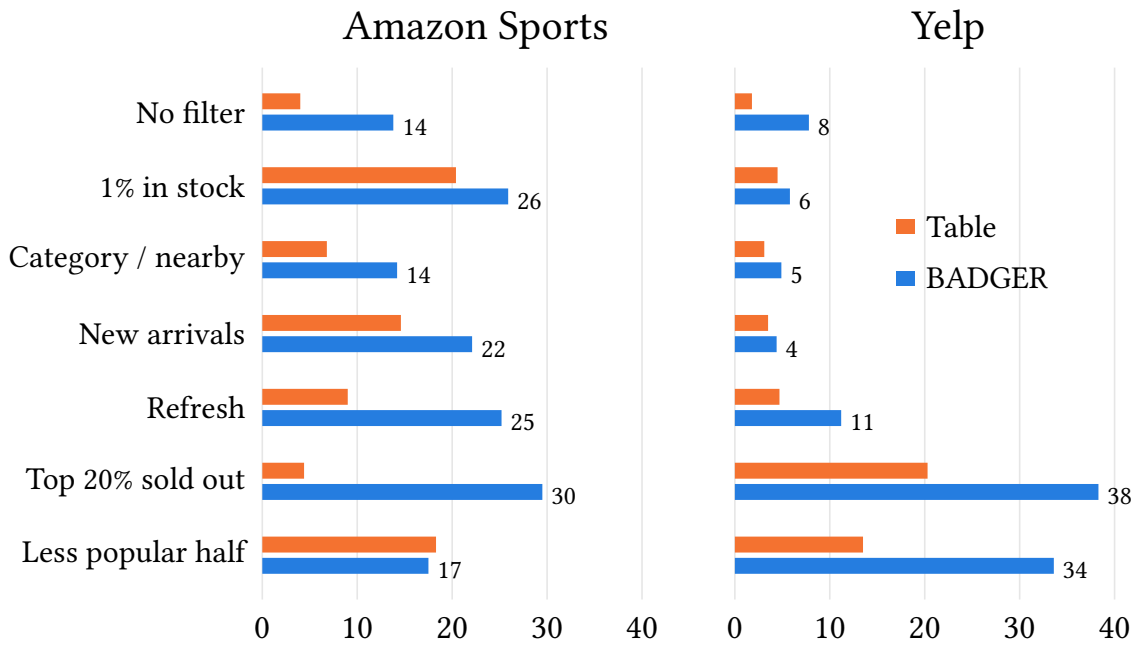}
    \end{groupplot}
  \end{tikzpicture}
  \caption{Harsher filters: gain (\%) of the average Recall@50 of the six backbones over blocking, beam 50. The numbers belong to \ours. First 16,000 test users whose
  target is available (1,156 to 16,000).}
  \Description{Bar chart for Amazon Sports and Yelp. BADGER gains 14 and 8 percent without a filter, 26 and 6 with 1 percent in stock, 14 and 5 within a category or nearby, 22 and 4 for
  new arrivals, 25 and 11 after a refresh, 30 and 38 when the top 20 percent are sold out, and 17 and 34 for the less popular half.}
  \label{fig:harsh}
\end{figure}

Figure~\ref{fig:harsh} adds six filters. \emph{1\% in stock} keeps each item with this probability, and
always the target. \emph{Category} (Sports) keeps the subcategory of the last item, and \emph{nearby} (Yelp) keeps businesses in operation
within 5 km of the last one. \emph{New arrivals} appeared in the last 90 days. The \emph{refresh} removes 50 items that another system,
EAGER, has just shown. The last two remove the 20\% most popular items or keep only the less popular half. The filters were fixed before
their results were known. We report all of them. On the single backbones, \ours{} has a higher Recall@50 than blocking in 71 of 72 settings (55
significant) and a higher Recall@10 in 69 (43 significant), and it is never significantly worse (Appendix~\ref{app:harsh}).

The first row of the figure shows what is not due to a filter. Table changes only the search and therefore shows how much blocking has lost. It gains about 20\% with 1\% in stock
on Sports and after the sell-out on Yelp, but only 3--7\% within one category or nearby. Blocking is thus nearly sufficient for some filters, among them price, closed
businesses and distance, and not for others, such as heavy takedowns and sell-outs. A deployed system has to expect both. After the sell-out only 1--3\% of the
targets are found by any method.

\subsection{What Do the Codebook and the Head Contribute?}
\label{sec:codebook-exp}

\begin{table}[t]
  \caption{Gain in Recall@10 (\%) of \ours{} over variants that change one choice. TIGER, beam 20, 109,722 users on Sports and 107,000 on Yelp (fewer for Hot). Mean of three training
  runs (written digit and names: one run). $\ast$: significant. The last two rows are measured on the groups of the $k$-means variant.}
  \label{tab:ablation}
  \footnotesize
  \begin{filltab}{l@{\hspace{4pt}} rrrr rrrr}
    \toprule
    & \multicolumn{4}{c}{Amazon Sports} & \multicolumn{4}{c}{Yelp} \\
    \cmidrule(lr){2-5}\cmidrule(lr){6-9}
    \ours{} compared with & None & 50\% & 90\% & Hot & None & 50\% & 90\% & Hot \\
    \midrule
    Text IDs, digit read & 7.8$^{\ast}$ & 8.1$^{\ast}$ & 6.8$^{\ast}$ & 17.6$^{\ast}$ & 13.4$^{\ast}$ & 11.7$^{\ast}$ & 11.3$^{\ast}$ & 18.9$^{\ast}$ \\
    Text IDs, digit written & 1.5 & 2.6$^{\ast}$ & 2.7$^{\ast}$ & 4.8 & 3.8$^{\ast}$ & 3.1$^{\ast}$ & 3.5$^{\ast}$ & 4.8$^{\ast}$ \\
    \midrule
    $k$-means groups & 1.1 & 1.4$^{\ast}$ & 0.9$^{\ast}$ & 5.7$^{\ast}$ & 1.7$^{\ast}$ & 1.2$^{\ast}$ & 0.7$^{\ast}$ & 0.3 \\
    Arbitrary group names & 2.0 & 1.3 & 0.0 & 0.2 & 0.4 & 1.0 & 1.1$^{\ast}$ & 3.4 \\
    Three trained digits & 1.6$^{\ast}$ & 2.2$^{\ast}$ & 1.5$^{\ast}$ & 7.0$^{\ast}$ & 1.5$^{\ast}$ & 1.5$^{\ast}$ & 1.0$^{\ast}$ & 3.2$^{\ast}$ \\
    Table of predictions & 0.0 & 0.0 & 1.0$^{\ast}$ & 3.8$^{\ast}$ & 1.1$^{\ast}$ & 1.2$^{\ast}$ & 1.7$^{\ast}$ & 6.1$^{\ast}$ \\
    \bottomrule
  \end{filltab}
\end{table}

\paragraph{The objective of the codebook matters most.} The comparison in \S\ref{sec:main} changes the codebook and the head together. Table~\ref{tab:ablation} changes one choice at
a time. We leave out every user whose history was used for the groups or for the tables. The first two rows replace our IDs by a text codebook, residual $k$-means on item text as in the
deployed TIGER, in the same kind of second head. When the last digit is read from the table, the text codebook is 7--13\% behind, and 18--19\% after the sell-out. When the head
writes the last digit, the text codebook can use the user information that is left in it (Table~\ref{tab:info}), but it takes 41 decoder positions instead of 21 and is still 1--5\% behind.
On Toys (20,000 users, one run) it is behind by 4\% and 1\% without a filter and at 50\%, both not significant, and by 9\% and 15\% at 90\% and after the sell-out, both significant.
The text head was trained with three digits, because writing the last digit requires it. This explains only a part of the difference, since a third trained digit costs
our own groups 1--2\% (3--7\% after a sell-out).

\paragraph{The other choices are small.} The $k$-means variant minimizes the same cost of Eq.~\eqref{eq:objective} with
KL $k$-means~\cite{dhillon2003divisive}, with 256 classes and 30,227 (Sports) and 18,945 (Yelp) groups set by hand. ``Table of predictions''
uses the mean prediction of the deployed model for 10,000 users. None of these choices is worth more than about
2\% without a filter or under random takedowns. The merge tree is slightly better than $k$-means and removes two numbers that would
have to be set. Purchase counts are at least as good as the model's own predictions, although they are further from them.

\begin{table}[t]
  \caption{The gain of \ours{} over Table in two steps, Recall@10 (\%), mean over the five filters of Table~\ref{tab:main}. ``Head'': the same second head trained on the existing IDs, compared with
  the deployed head, both with the table. ``IDs'': our IDs compared with the existing IDs in this second head. In parentheses: number of filters with a significant gain\,/\,loss.}
  \label{tab:ownids}
  \footnotesize
  \begin{filltab}{l rr rr}
    \toprule
    & \multicolumn{2}{c}{Amazon Sports} & \multicolumn{2}{c}{Yelp} \\
    \cmidrule(lr){2-3}\cmidrule(lr){4-5}
    Backbone & Head & IDs & Head & IDs \\
    \midrule
    TIGER & 3.6 (1/0) & 1.2 (0/0) & 9.2 (5/0) & 3.7 (1/0) \\
    P5-CID & $-$2.9 (0/0) & 16.8 (5/0) & 0.5 (1/0) & $-$1.6 (0/0) \\
    LETTER & 1.9 (2/0) & 16.3 (4/0) & 4.3 (3/0) & 8.2 (4/0) \\
    SEATER & $-$3.8 (0/1) & 13.2 (4/0) & $-$3.5 (0/2) & 9.8 (5/0) \\
    ETEGRec & 2.1 (1/0) & 10.2 (4/0) & $-$1.0 (0/0) & 8.1 (5/0) \\
    TIGER-SAS & 1.0 (0/0) & 11.1 (3/0) & 0.1 (0/0) & 3.0 (1/0) \\
    \bottomrule
  \end{filltab}
\end{table}

\paragraph{Head or IDs?} A second training run can raise recall by itself, whatever IDs it uses. We therefore also trained the same second head on the backbone's own IDs. It writes all of
their digits and uses the purchase table in the search. Table~\ref{tab:ownids} splits the gain of \ours{} over Table into the two steps. On the five backbones other than TIGER the
additional head alone changes nothing on average ($-0.1\%$). Our IDs in the same head raise Recall@10 in 46 of 50 settings (35 significant, none significantly lower), by 13.5\% on
average on Sports and 5.5\% on Yelp, with 21 decoder positions instead of 41 to 101. In Recall@50 all 50 differences are positive.

The result is not the same everywhere. With TIGER the additional head contributes more than the IDs, and the clearest advantage of our IDs there is that they need half the decoder positions.
With P5-CID on Yelp the IDs do not improve Recall@10, and Recall@50 rises by at most 3\%. The comparison favors our IDs for SEATER, whose own decoder has one
vector for every node of its tree, while our head shares the codes of a digit between all nodes. Without SEATER, our IDs
are better in 36 of 40 settings (26 significant). Appendix~\ref{app:ownids} gives the absolute values.

\subsection{Cost}
\label{sec:cost}

We measure the search on one GPU without other load, with the same decoder implementation for all methods and without the encoder, which takes about 1 ms. With TIGER on Sports, one request
takes 2.2 ms with \ours{} and 4.3 ms with blocking. For 64 requests the times are 4.7 and 6.4 ms at beam 20, and 5.6 and 9.4 ms at beam 50. On Yelp they are 3.2 and 5.5 ms, and 4.0 and
8.6 ms. Including the encoder, \ours{} is 1.6 times faster for one request and 1.3--1.5 times for 64 at beam 20. The table adds at most 0.4 ms to blocking. A third of the decoder positions is not a
third of the time, because a class can hold many groups (up to 1,309 on Sports and 356 on Yelp) and all of them are scored. The table has one number per item. It is a count of past purchases,
and it does not change when items become unavailable.

\paragraph{Certified exact search.} SIDECAR~\cite{sidecar2026} certifies the exact top items of a head by branch and bound. It was not proposed for filters, but it can be used with them. Its
proof then has to expand every branching prefix that is more likely than the tenth best available item, whatever draft it uses. We count these prefixes for the deployed TIGER on the first
4,000 test users. This is our own computation, not the official code, and it favors SIDECAR, since the draft and unsuccessful expansions are free. The prefixes can be evaluated in parallel, so
their number is not proportional to time. On Sports the median rises from 105 without a filter to 236 at 90\% takedown and 392 after a sell-out, and on Yelp from 86 to 114 and 204. \ours{} always
uses 21. Its Recall@10 does not differ significantly from that of the exact list on Sports and is 7--22\% higher in four of five settings on Yelp, where the second head is the better predictor.

\subsection{Comparison with a Second Recommender}
\label{sec:isd}

\begin{table*}[t]
  \caption{Methods with a second recommender. Recall (\%), mean over the six backbones with one decoder, 20,000 test users. ISD: Item-Supported Decoding, extended to filters, with two
  rankers. ``\ours{} + ISD'': ISD inside the search of \ours. ``SASRec alone'' ranks all available items without a generative recommender.}
  \label{tab:isd}
  \footnotesize
  \begin{filltab}{l rrrrr rrrrr rrrrr}
    \toprule
    & \multicolumn{5}{c}{Amazon Sports} & \multicolumn{5}{c}{Yelp} & \multicolumn{5}{c}{Amazon Toys} \\
    \cmidrule(lr){2-6}\cmidrule(lr){7-11}\cmidrule(lr){12-16}
    Method & None & 50\% & 90\% & Hot & Price & None & 50\% & 90\% & Hot & Open & None & 50\% & 90\% & Hot & Price \\
    \midrule
    \tabinput{tables/isd.tex}
    \bottomrule
  \end{filltab}
\end{table*}

Item-Supported Decoding~\cite{wang2026isd} also protects good prefixes without retraining. It ranks the 50 items that a second
recommender finds best for this user, fuses the rank of a prefix under the decoder with the best rank of an item below it, and orders
the finished items by the same fusion. It was not proposed for filters. We extend it in a way that favors it: the 50 items are chosen
among the available ones. We test two of its rankers with the published settings (Table~\ref{tab:isd}). The first uses purchase statistics and needs no second neural network. The
window for co-consumption is not given, so we chose it for ISD on validation purchases of TIGER. There ISD was better when its ranking only
selects prefixes and the decoder orders the finished items, so we report this version. The other ranker is
SASRec~\cite{kang2018sasrec}, a sequential recommender trained on the same purchases, with the full fusion, which is its better version.

\paragraph{Without a second network, the list length decides.} With purchase statistics, ISD is the stronger method for short lists and \ours{} for longer ones. In Recall@10, \ours{} is
significantly better in 18 of 90 settings and significantly worse in 36. On Sports \ours{} is a third higher at 90\% takedown, but 27\%
lower after the sell-out of popular items. On Yelp the two are level on average. On Toys ISD is better, except at 90\% takedown. In Recall@50 \ours{} is significantly better in 63 settings
and significantly worse in at most 16, mostly on Toys, and its mean advantage is 14\%.
The filters of \S\ref{sec:harsh} give the same picture (18 better and 18 worse of 72 for Recall@10, 44 and 12 for Recall@50). \ours{} also
needs 21 decoder positions instead of 41 to 101, and its table is the same for every request, whereas ISD ranks the available items for each
user.

\paragraph{When does this ranker help?} It knows which items are bought right after each other. We therefore split the test purchases, after we had seen these
results. Of all test purchases, 25\% on Sports and Yelp and 32\% on Toys were made within a day of the previous one. On Toys the ranker alone finds 8.4\% of these
among its first ten items without a filter, but only 1.0\% of the later purchases. For the later purchases, the Recall@50 of \ours{} is higher than that of ISD in 80 of 90 settings
(74 significant, four significantly lower). ISD thus mainly adds items that are bought together with the last one, which our table cannot know.

\paragraph{ISD with SASRec is the stronger method.} With this ranker, \ours{} is significantly worse than ISD in 85 of 90 settings in Recall@10 and in 67 in Recall@50, by 23\% and 12\% on
average. Most of this strength comes from SASRec and not from the search. SASRec alone is better than \ours{} in Recall@10 in 81 of 90 settings (75 significant) and in Recall@50 in 66 (58
significant), and ISD raises its Recall@10 by only 2\%. SASRec has a vector for every item and 14--21M parameters,
against 3.1M for TIGER, and scores all available items for every request. Where such a second recommender can be run, ISD with it is
the better choice than \ours{} alone. \ours{} improves a deployed generative recommender without a second one, and we do not claim that
the result is better than a well-trained sequential recommender.

\paragraph{The two can be combined.} ISD adds what this user may want next, and the table adds what is left of a branch. Inside the search of \ours, with 21 decoder positions, ISD has a
higher Recall@50 than on the existing IDs in all 90 settings with the statistics (88 significant) and in 84 with SASRec (63 significant, one significantly
lower). In Recall@10 it is higher in 70 settings with the statistics (57 significant, four significantly lower) and in 72 with SASRec (21 significant, two significantly lower). With SASRec the gain is small,
4\% in Recall@50 and 1\% in Recall@10. The combination also has a higher Recall@50 than ISD with our table on the existing IDs, in 90 and 82 settings, so the codebook
contributes to it. With the statistics it is not always better than \ours{} alone: its Recall@10 is 15\% higher on average, but its Recall@50 is about 4\% lower on Sports and Yelp.

\subsection{Where the Method Does Not Help}
\label{sec:limits}

\paragraph{A backbone that hardly loses.} EAGER has two decoders with different codebooks and at most three items per group. Blocking
keeps 98--100\% of its reachable Recall@10 under random takedowns on Sports and Yelp, so there is almost nothing to repair. In 11
of the 15 settings \ours{} and blocking do not differ significantly in Recall@10. \ours{} is better on Yelp at 90\% takedown (2\%) and after
the sell-out (8\%), and worse at 90\% takedown on Sports (3\%) and Toys (4\%). It is never significantly better than Table and
significantly worse in four settings. When the search loses nothing, only the quality of the new decoders counts. The rules of
\S\ref{sec:codebook} give EAGER 48,000 to 131,000 groups with 1.2--2.3 items each, so the table decides little, and on Sports and Toys the new
decoders do not reach the original ones. For such a backbone the existing head should be kept, with the table if popular items sell out. Appendix~\ref{app:eager} gives further filters.
EAGER does lose when the 20\% most popular items are gone and, on Yelp, when only the less popular half may be shown. There \ours{} is
25--41\% better than blocking in Recall@50, but not better than Table.

\paragraph{A catalog in which the choice is personal.} On Goodreads Comics, \ours{} is 3--9\% worse than blocking in seven of ten settings
and better only at 90\% takedown (Appendix~\ref{app:comics}). Comics are series. A reader of the third volume wants the fourth, a reader
of the seventh wants the eighth, and no shared number can serve both. Proposition~\ref{prop:table} predicts this, and it can be seen before
any training: the user information that is left inside our groups is 0.118 nats there, 9 to 16 times the values of Table~\ref{tab:info}. We
recommend to compute this number first.

\subsection{New Items}
\label{sec:newitems}

Can an item that arrives after training be recommended? We remove 5\% of the items at random with all their purchases and train TIGER and the second head
without them, for 10 epochs each, so the values are not comparable with Table~\ref{tab:main}. Then we add the new items without any training. Each one has a text ID, so the deployed model can score it, and joins
the group for which Eq.~\eqref{eq:objective} grows least. As a check we took out 1,000 old items from groups of three or more. Of these, 74\% on Sports and 85\% on Yelp returned to their own group.

This works on a page that shows only new items. There the Recall@50 of \ours{} is 50\% (Sports) and 39\% (Yelp) higher than that of
blocking before any purchase is recorded, and two to three times as high once 10\% of the purchases are in the table (Appendix~\ref{app:cold}). Among old items, however, new ones are almost never
found. The deployed model gives all of them together only 0.4--0.5\% of its probability, and without purchases the table gives them almost no share. At 90\% takedown \ours{} then finds none
and is worse than blocking. Once all purchases are recorded, still without training, it finds 7.8\% on Sports and 23.0\% on Yelp,
against 2.2\% and 3.5\% for blocking. Without a filter, new items stay rare for every method. The recommendation of old items does not suffer.

\section{Related Work}
\label{sec:related}

\paragraph{Filters in generative recommendation.} Production systems restrict beam search to a trie of valid IDs and remove
branches without an available item. The work on this step makes the test faster: sparse tries on
accelerators~\cite{static2026}, bitmaps for ad targeting~\cite{grace2026}, metadata sets on trie
edges~\cite{routingtrie2026}, count masks for live eligibility~\cite{legit2026} and prefix indexes over real-time
supply~\cite{localsupply2026}. ZeroGR also renormalizes over the remaining children~\cite{zerogr2026}. All of them rank a
surviving branch by a probability that includes unavailable items. RoutingTrie names the resulting crowding of the beam as
an open limitation~\cite{routingtrie2026}. We address this limitation, and our table can be combined with any of these
indexes. In systems with several retrieval routes, an item can also be lost between the stages, and FunnelAudit traces which
route or policy is responsible~\cite{li2026funnelaudit}. We study the loss inside one generative recommender.

\paragraph{Codebooks.} Semantic IDs are built from item text~\cite{rajput2023tiger}, from co-purchases~\cite{hua2023}, from
embeddings of a sequential recommender~\cite{si2023} or from both text and
behavior~\cite{zheng2023,wang2024letter,wang2024eager}, and they can be learned together with the generator~\cite{liu2024}.
Their objective is the accuracy of the unfiltered list. Hou et al.\ analyze how a shared prefix limits what an
autoregressive model can express~\cite{hou2026}. Our objective is different: the shares inside a group should not depend on the
user, so that the last digit can be read from a table under any filter. The IDs are an addition to the existing ones and do not
replace them.

\paragraph{Lost items in beam search.} Several works study relevant items that a beam loses without any filter. They train the
model for beam search~\cite{bear2026}, widen the first step~\cite{firststep2026}, complete the candidates after the
search~\cite{beyondbeam2026} or certify the exact list with speculative decoding~\cite{sidecar2026}. Closest to our table is
Item-Supported Decoding (ISD)~\cite{wang2026isd}. It keeps a prefix when an item below it is ranked high by a second recommender or by
transition statistics, and also needs no retraining. That ranking is computed for every user, it is fused with the ranks of the
decoder, and request-time filters are not studied. Our table is one number per item for all users, it corrects the probability of a
prefix for the items that are gone, and we build the codebook for it. We extend ISD to filters and compare with it in
\S\ref{sec:isd}. Others replace the
stepwise search by a single step or by item scores~\cite{cai2026,digr2026}. Wu et al.\ analyze the limits of constrained
decoding in generative retrieval~\cite{wu2025constrained}.

\paragraph{Look-ahead and trees.} Tree-based retrieval trains node scores that equal the best score below the
node~\cite{zhu2018tdm,zhuo2020otm}. PAG guides the decoder with document scores that are computed in
advance~\cite{zeng2024pag}, and ProphetNet-Ads looks one token ahead in a trie~\cite{prophetnetads2020}. Ctrl-G estimates
whether a continuation can satisfy a constraint with a tractable model distilled from the language
model~\cite{zhang2024ctrlg}. These methods need a per-user computation for the look-ahead or fix it for one corpus. Our look-ahead is
a static table of purchase counts. It already helps on existing IDs, and the codebook makes it accurate enough to replace the
last digit.

\paragraph{Cluster and item scores.} Writing $P(i \mid u)$ as $P(g \mid u)\,P(i \mid g)$ goes back to class-based language
models~\cite{brown1992class}. Streaming VQ ranks items by a personalized cluster score and an item bias that does not depend
on the user~\cite{bin2025}. We share this form of the score. We differ in that the clusters are optimized so that the form
is accurate, and in that it is used to search a generative model under filters.

\section{Limitations and Conclusion}
\label{sec:conclusion}

\paragraph{Limitations.} The method is not suited to catalogs in which similar items are chosen for personal reasons, such as the next
volume of a series. On Goodreads Comics it is worse than blocking in most settings (Appendix~\ref{app:comics}). The user information inside
the groups should be measured before the method is used. On EAGER, a strong backbone with two decoders, \ours{} does not differ significantly
from blocking in most settings and is 3--4\% worse at 90\% takedown on two of three datasets. With TIGER, more of the gain over the table
comes from the second head than from the new IDs. For filters such as price, closed businesses, category or distance, the gain over blocking is about the
same as without a filter. Most of it then comes from better predictions and not from the repaired search. The table is the same for all users and does not know which items are bought together. On Toys, and when
popular items sell out on Sports, Item-Supported Decoding therefore finds more targets among the first ten items than \ours{} alone. With SASRec as a second recommender it is better than
\ours{} alone in most settings on all three datasets. Without a filter, SASRec alone also has a higher Recall@10 there than every backbone we use. Our results therefore show how to improve a deployed
generative recommender under filters, not that it is the best recommender for these catalogs. The backbones are our own implementations. P5-CID, LETTER, ETEGRec, TIGER-SAS and EAGER were trained for 10 to
20 epochs, fewer than some of their authors recommend, and the validation recall of some was still rising slowly on Yelp. Their absolute recall
may therefore be below their best. The second head writes no item probabilities and can only be used together with the table. A backbone that
memorizes its training data exposes this memory to the second head through the frozen encoder. We observe this with EAGER, so the stopping point
of its new decoders must be chosen by validation recall and not by log-loss. New items can join the groups without training, but until
their purchases are recorded in the table, they are hardly ever found among old items (\S\ref{sec:newitems}). Three seeds were used only for the second head on Sports and Yelp. The backbones and the results on Toys come from one
training run. The experiments are
offline, on catalogs of about $10^5$ items.

\paragraph{Conclusion.} Real-time filters break the assumption behind the scores of beam search, because a branch keeps the
probability of items that are gone. A table of purchase shares inside the search repairs most of this for every filter at once, also on
existing IDs. A codebook whose groups contain items that are wanted by the same users makes the table accurate enough to replace the last
digit. With a second head it can be added to a deployed model without a change to what is already online, and it gives higher recall with a third of
the decoder positions.

\section*{Use of Generative AI}

We used Claude (Anthropic), through the tool Claude Code. It searched the literature, suggested and compared design alternatives, wrote most of the code, ran the experiments, and analyzed the results. The authors chose the research problem, decided on the method, the experiments and the claims, and take full responsibility for the content of the paper, including its references.

\bibliographystyle{ACM-Reference-Format}
\bibliography{refs}

\appendix
\section{Proofs}
\label{app:proofs}

\paragraph{Proof of Proposition~\ref{prop:exact}.} For an available item $i$ and a node $n \ni i$ we have $P(i \mid u) =
P(n \mid u)\,P(i \mid n, u)$, so the assumption gives
\begin{equation}
  e^{-\varepsilon} P(i \mid u) \le \hat P_n(i \mid u) \le e^{\varepsilon} P(i \mid u)
  \label{eq:sandwich}
\end{equation}
for $n = c(i)$ and $n = g(i)$. Let $T$ be the $K$ available items with the largest $\hat P_{c}$. They lie in at most $K \le B$
classes. These classes are ranked before all classes that hold no item of $T$, so all of them are kept.

Let $j \le K$. There are $j$ available items with probability at least $p^*_j$, and by Eq.~\eqref{eq:sandwich} their estimates
are at least $e^{-\varepsilon} p^*_j$. The $j$ best estimates in $T$ are therefore at least $e^{-\varepsilon} p^*_j$, and the
corresponding items have probability at least $e^{-2\varepsilon} p^*_j$. In the last step these $j$ items are among the
candidates, and their scores $\hat P_g$ are at least $e^{-3\varepsilon} p^*_j$. The $j$-th returned item has a score at least
this large, hence a probability of at least $e^{-4\varepsilon} p^*_j$. For $\varepsilon = 0$ the scores equal the
probabilities and the list is correct up to ties. \qed

\paragraph{Proof of Proposition~\ref{prop:table}.} Since $G$ is a function of $I$, $P(i \mid u) = P(g \mid u)\,P(i \mid g, u)$ with
$g = g(i)$. Hence
\begin{align}
  &\E_U\,\KL\bigl(P(I \mid U)\,\|\,P(G \mid U)\,t(I \mid G)\bigr)
  = \E\Bigl[\log \frac{P(I \mid G, U)}{t(I \mid G)}\Bigr] \nonumber \\
  &\quad = \E\Bigl[\log \frac{P(I \mid G, U)}{P(I \mid G)}\Bigr] + \E\Bigl[\log \frac{P(I \mid G)}{t(I \mid G)}\Bigr].
\end{align}
The first term is $I(U; I \mid G)$ and the second is $\E_G\,\KL(P(I \mid G)\,\|\,t(I \mid G)) \ge 0$, with equality for $t(i
\mid g) = P(i \mid g) = P(i)/P(g)$, where $P(i) = \E_U P(i \mid U)$ is the average prediction of the model. \qed

\paragraph{Derivation of Eq.~\eqref{eq:objective}.} Because $G$ is a function of $I$, $I(U; I \mid G) = I(U; I) - I(U; G)$, and
\begin{equation}
  I(U; I) - I(U; G) = \sum_{i} P(i) \sum_u P(u \mid i) \log \frac{P(u \mid i)}{P(u \mid g(i))},
\end{equation}
which is the stated sum of KL divergences. \qed

\section{NDCG and Longer Lists}
\label{app:r50}

Tables~\ref{tab:n10} and~\ref{tab:r50} give the results of \S\ref{sec:main} as NDCG@10 and for lists of 50 items.

\begin{table*}[t]
  \caption{NDCG@10 (\%) under filters, beam 20, 20,000 test users. Marks as in Table~\ref{tab:main}.}
  \label{tab:n10}
  \footnotesize
  \begin{filltab}{ll rrrrr rrrrr rrrrr}
    \toprule
    & & \multicolumn{5}{c}{Amazon Sports} & \multicolumn{5}{c}{Yelp} & \multicolumn{5}{c}{Amazon Toys} \\
    \cmidrule(lr){3-7}\cmidrule(lr){8-12}\cmidrule(lr){13-17}
    Backbone & Method & None & 50\% & 90\% & Hot & Price & None & 50\% & 90\% & Hot & Open & None & 50\% & 90\% & Hot & Price \\
    \midrule
    \tabinput{tables/n10.tex}
    \bottomrule
  \end{filltab}
\end{table*}

\begin{table*}[t]
  \caption{Recall@50 (\%) under filters, beam 50, 20,000 test users. Marks as in Table~\ref{tab:main}.}
  \label{tab:r50}
  \footnotesize
  \begin{filltab}{ll rrrrr rrrrr rrrrr}
    \toprule
    & & \multicolumn{5}{c}{Amazon Sports} & \multicolumn{5}{c}{Yelp} & \multicolumn{5}{c}{Amazon Toys} \\
    \cmidrule(lr){3-7}\cmidrule(lr){8-12}\cmidrule(lr){13-17}
    Backbone & Method & None & 50\% & 90\% & Hot & Price & None & 50\% & 90\% & Hot & Open & None & 50\% & 90\% & Hot & Price \\
    \midrule
    \tabinput{tables/r50.tex}
    \bottomrule
  \end{filltab}
\end{table*}

\section{Harsher Filters by Backbone}
\label{app:harsh}

\begin{table*}[t]
  \caption{Recall@50 (\%) under the filters of Figure~\ref{fig:harsh}, beam 50. Marks as in Table~\ref{tab:main}. ``Half'': less popular half.}
  \label{tab:harshfull}
  \footnotesize
  \begin{filltab}{ll rrrrrr rrrrrr}
    \toprule
    & & \multicolumn{6}{c}{Amazon Sports} & \multicolumn{6}{c}{Yelp} \\
    \cmidrule(lr){3-8}\cmidrule(lr){9-14}
    Backbone & Method & 1\% & Category & New & Refresh & Sold out & Half & 1\% & Nearby & New & Refresh & Sold out & Half \\
    \midrule
    \tabinput{tables/six_stress_full.tex}
    \bottomrule
  \end{filltab}
\end{table*}

Table~\ref{tab:harshfull} lists the backbones behind Figure~\ref{fig:harsh}. Blocking loses most with TIGER, P5-CID and LETTER, as under random
takedowns. Compared with Table, \ours{} is higher in 66 of 72 settings in Recall@50 (41 significant, none significantly lower) and in 61 in Recall@10
(25 significant, one significantly lower: SEATER on Yelp with 1\% in stock, by 0.9\%).

\section{A Larger TIGER}
\label{app:wide}

\begin{table}[t]
  \caption{TIGER with 3.1M and with 12.1M parameters on Yelp, Recall (\%), beam 20 for 10 items and beam 50 for 50, 20,000 test users. Marks as in Table~\ref{tab:main}.}
  \label{tab:wide}
  \footnotesize
  \begin{filltab}{lllrrrrr}
    \toprule
    & Size & Method & None & 50\% & 90\% & Hot & Open \\
    \midrule
    \multirow{6}{*}{@10} & 3.1M & Blocking & 3.67 & 5.62 & 13.29 & 1.95 & 4.01 \\
     & & Table & 3.97 & 6.44 & 17.23 & 2.25 & 4.29 \\
     & & \ours & 4.42 & 7.18 & 18.82 & 2.70 & 4.88 \\
     & 12.1M & Blocking & 4.35 & 7.01 & 15.92 & 2.62 & 4.83 \\
     & & Table & 4.53 & 7.70 & 19.88 & 2.97 & 4.92 \\
     & & \ours & 4.96 & 7.92$^{t}$ & 21.32 & 3.28$^{t}$ & 5.50 \\
    \midrule
    \multirow{6}{*}{@50} & 3.1M & Blocking & 11.13 & 15.20 & 29.38 & 6.12 & 12.45 \\
     & & Table & 11.72 & 17.49 & 38.42 & 7.27 & 12.93 \\
     & & \ours & 13.11 & 18.96 & 41.70 & 8.74 & 14.49 \\
     & 12.1M & Blocking & 13.26 & 18.05 & 32.63 & 8.19 & 14.65 \\
     & & Table & 13.84 & 19.92 & 41.49 & 9.72 & 15.06 \\
     & & \ours & 14.56 & 21.73 & 45.55 & 10.50 & 16.18 \\
    \bottomrule
  \end{filltab}
\end{table}

Table~\ref{tab:wide} gives the values. The larger TIGER has width 256, 8 heads and feed-forward width 2,048. It is trained for 10 epochs like the other backbones, and the last epoch is
used. The rules of \S\ref{sec:codebook} give 213 classes and 32,022 groups. The second head has the same width and 6.7M parameters. We fixed the size, the dataset and the evaluation before
the run and tried no other. SASRec alone remains better than the larger TIGER with \ours, by 6--26\% in Recall@10.

\section{Existing IDs in the Second Head}
\label{app:ownids}

\begin{table*}[t]
  \caption{The second head trained on the existing IDs, Recall@10 (\%), beam 20, 20,000 test users, one training run. ``Written'': last digit
  by the head. ``Read'': last digit from the table. The values of \ours{} are in Table~\ref{tab:main}.}
  \label{tab:ownabs}
  \footnotesize
  \begin{filltab}{ll rrrrr rrrrr}
    \toprule
    & & \multicolumn{5}{c}{Amazon Sports} & \multicolumn{5}{c}{Yelp} \\
    \cmidrule(lr){3-7}\cmidrule(lr){8-12}
    Backbone & Last digit & None & 50\% & 90\% & Hot & Price & None & 50\% & 90\% & Hot & Open \\
    \midrule
    \tabinput{tables/ownids_abs.tex}
    \bottomrule
  \end{filltab}
\end{table*}

Table~\ref{tab:ownabs} gives the values behind Table~\ref{tab:ownids}. The second head is trained as in \S\ref{sec:head}, with the same seed,
learning rate and number of epochs, but on all digits of the existing IDs, since they are needed to name an item. For TIGER we use the text
codebook of \S\ref{sec:codebook-exp}: the first two digits of the deployed IDs and a third that numbers the items of a group. For TIGER, P5-CID
and SEATER the written last digit is usually better than the read one. For LETTER, ETEGRec and TIGER-SAS the two are almost level,
because the digits before the last one already identify nearly every item (1.01--1.03 items per prefix). When both read the last digit from the table, \ours{} is better in
59 of 60 settings (47 significant).

\section{A Closer Look at EAGER}
\label{app:eager}

This section concerns Sports and Yelp.

\paragraph{Why blocking works here.} EAGER has two decoders with different codebooks and at most three items per group. We ran each decoder alone
to see why it hardly loses (Sports, 8,000 users, 90\% takedown). The decoder with the behavior codebook keeps 100\% of its reachable
Recall@10 (95\% interval 97--103\%) and the one with the text codebook 92\% (89--96\%). The second decoder is therefore not the reason, and small
groups are not enough, since both codebooks have them. What the codebook is built from matters. The same holds for one network with two
codebooks: blocking keeps 71\% for TIGER with text vectors and 95\% with behavior vectors (76\% and 97\% on Yelp), although the group sizes
differ there too.

\paragraph{Fewer decoder positions.} EAGER evaluates $1+2B$ positions per decoder in its search and \ours{} $1+B$. With 21 positions for both
(beam 10 and beam 20), \ours{} is 6\% better than blocking at 90\% takedown on both datasets and 25\% better on Yelp after the sell-out. The other
settings do not differ significantly. The table on the existing codebooks is stronger: at 21 positions \ours{} is 2\% better than it on Yelp at 90\%
takedown and 6\% worse on Sports at 50\%, and otherwise level. With 11 positions, \ours{} has a Recall@10 of 9.40 on Sports and 22.95 on Yelp at 90\%
takedown, compared with 9.71 and 22.54 for EAGER with 41. Both methods also score their merged candidates once more, which these counts
leave out.

\paragraph{When does EAGER fail?} Blocking gives a branch its old probability. It must fail when this probability came from items that
are gone while the branch still holds others. We tested this with the filters of \S\ref{sec:harsh}. Blocking holds when 1\% of the
catalog is in stock, for one category or nearby businesses, and mostly for new arrivals. These filters are not tied to what the
model finds likely. It fails when the most popular 20\% are sold out (77\% of the reachable Recall@50 on both datasets) and, on
Yelp, when only the less popular half may be shown (71\%). There \ours{} has a higher Recall@50 than blocking, by 25\%
on Sports and 33\% on Yelp after the sell-out and by 41\% for the less popular half on Yelp. The table on EAGER's own codebooks repairs
as much: its differences to \ours{} in these three settings lie between $-9\%$ and $+6\%$ and are not significant. On Sports \ours{} is 1--2\% worse than
blocking when 1\% of the catalog is in stock and 6\% worse in Recall@50 within one category.

The refresh removes the 50 items a user has just seen. If EAGER itself produced this list, blocking keeps 85\% and 91\% of the reachable
Recall@50, and \ours{} finds 10\% (not significant) and 14\% more. Part of this gain is not a repair: the remaining users are those for whom EAGER was wrong,
so any second model has an advantage. With the list of a third system, TIGER, which we added later as a control, blocking keeps 95\% and 99\%, and only a 3\%
gain on Yelp remains significant.

\begin{table*}[t]
  \caption{Backbones and the second heads added to them. Parameters in millions and sizes of our codebooks, Sports\,/\,Yelp\,/\,Toys. The
  parameters of SEATER and EAGER are mostly embeddings of items and IDs. The new heads of EAGER contain 3.3M parameters without their ID
  embeddings. Its classes and groups are the means of its two codebooks.}
  \label{tab:backbones}
  \footnotesize
  \begin{filltab}{llllllll}
    \toprule
    Backbone & Source of the IDs & Digits & Training epochs & Backbone & Second head & Classes & Groups \\
    \midrule
    TIGER & text vectors & 4 & 60\,/\,18 + 3\,/\,40 & 3.1\,/\,3.1\,/\,3.1 & 1.9\,/\,1.7\,/\,2.4 & 90\,/\,163\,/\,68 & 42,792\,/\,16,381\,/\,53,524 \\
    TIGER-SAS & SASRec vectors & 4 & 10 & 3.1\,/\,3.1\,/\,3.1 & 2.1\,/\,1.7\,/\,2.1 & 67\,/\,253\,/\,90 & 23,052\,/\,6,940\,/\,44,620 \\
    P5-CID & co-purchase graph & 3 & 10 & 3.1\,/\,3.1\,/\,3.2 & 2.5\,/\,1.7\,/\,3.5 & 53\,/\,197\,/\,56 & 50,171\,/\,4,978\,/\,50,556 \\
    LETTER & text aligned with SASRec & 5 & 10 & 3.2\,/\,3.2\,/\,3.2 & 1.9\,/\,1.7\,/\,2.1 & 56\,/\,167\,/\,54 & 20,263\,/\,8,058\,/\,29,023 \\
    ETEGRec & SASRec, learned jointly & 4 & 10 joint + 10 fixed IDs & 3.1\,/\,3.1\,/\,3.1 & 2.2\,/\,1.7\,/\,3.1 & 77\,/\,256\,/\,73 & 48,111\,/\,9,465\,/\,65,994 \\
    SEATER & SASRec, balanced tree & 6 & early stop, 30\,/\,36\,/\,30 & 12.5\,/\,9.5\,/\,12.9 & 2.7\,/\,1.8\,/\,3.0 & 59\,/\,315\,/\,58 & 104,919\,/\,39,228\,/\,105,425 \\
    EAGER & SASRec and text vectors & 3 + 3 & 10, best by validation & 100.9\,/\,76.9\,/\,103.8 & 30.9\,/\,16.8\,/\,36.4 & 62\,/\,355\,/\,73 & 107,805\,/\,52,255\,/\,129,433 \\
    \bottomrule
  \end{filltab}
\end{table*}

\section{A Dataset on Which the Method Fails}
\label{app:comics}

\begin{table}[t]
  \caption{Goodreads Comics, Recall@10 (\%), beam 20, 20,000 test users. Marks as in Table~\ref{tab:main}. ``Lang.'' keeps the languages in
  which the user has read before. Editions without a language entry stay available.}
  \label{tab:comics}
  \small
  \begin{filltab}{ll rrrrr}
    \toprule
    Backbone & Method & None & 50\% & 90\% & Hot & Lang. \\
    \midrule
    \tabinput{tables/r10_comics.tex}
    \bottomrule
  \end{filltab}
\end{table}

We ran the same method on the Comics \& Graphic category of Goodreads~\cite{wan2018} (105,477 users, 60,748 items, 4,434,689 interactions, mean
length 42.0), with TIGER trained for 20 epochs and P5-CID for 10. Table~\ref{tab:comics} gives the result. \ours{} is 3--9\% worse than blocking in seven of ten
settings and level in one. It is better only at 90\% takedown, by 14\% with TIGER and 1\% with P5-CID. In NDCG@10 it is worse in nine of ten. Recall@10 without a filter is about ten
times as high as on the other datasets, because the next item is often the next volume of a series that the user is reading.

The choice between similar items is then highly personal. On users who were not used for the groups, the information left inside the groups is 0.459
nats for a text codebook and 0.118 for ours, compared with 0.007--0.013 for ours on the other datasets (Table~\ref{tab:info}). The value can
be computed from the backbone's predictions before a second head is trained. Four datasets are too few to give a threshold.

The table and the second head remain useful on such data, but our groups do not. The table on the existing IDs of TIGER is 11\% better than
blocking at 90\% takedown and level without a filter. A text codebook in our second head that also writes the last digit is 1--4\% better than blocking and
12\% at 90\%.

\section{New Items in Detail}
\label{app:cold}

\begin{table}[t]
  \caption{New items that are added without training, TIGER, Recall@50 (\%), beam 50, 10,000 test users per part. ``Table'' in the second column: how many of the
  purchases of the new items have been recorded in the purchase table. $\ast$ and $\downarrow$: \ours{} is significantly better and worse than blocking (B). T: table on the existing IDs.}
  \label{tab:cold}
  \footnotesize
  \begin{filltab}{ll rrr rrr}
    \toprule
    & & \multicolumn{3}{c}{Sports} & \multicolumn{3}{c}{Yelp} \\
    \cmidrule(lr){3-5}\cmidrule(lr){6-8}
    Filter & Table & B & T & \ours & B & T & \ours \\
    \midrule
    \tabinput{tables/cold.tex}
    \bottomrule
  \end{filltab}
\end{table}

Table~\ref{tab:cold} gives Recall@50. Recall@10 shows the same pattern. There are 7,812 new items on Sports and 5,467 on Yelp. Their purchases are removed from the training data and from the histories of all users. Their text
IDs come from the existing text codebook, which was fitted on the texts of all items and uses no purchases. The rule based on Eq.~\eqref{eq:objective} was fixed as the main rule before the experiment. The rule based on text
is slightly better in most settings with new items. The two rules choose the same class for 74\% (Sports) and 63\% (Yelp) of the new items, but the same group for only 13\% and 30\%.
The recorded purchases thus matter more than the rule. Counting every new item like the median old item is not enough: at 90\% takedown \ours{} then finds 1.4\% on Sports and 2.8\% on Yelp in
Recall@50, still less than blocking. For old items, the Recall@50 of \ours{} is 18\% higher than that of blocking without a filter and 40--76\% higher at 90\% takedown.

\section{Implementation Details}
\label{app:details}

\paragraph{Networks.} TIGER has a transformer encoder and decoder of width 128 with 4 heads, 4 layers each and feed-forward width
1,024. The second head of a TIGER-shaped backbone is a decoder of the same size. For SEATER and EAGER, a small trained layer
maps the frozen encoder states to the second head. Table~\ref{tab:backbones} lists the backbones.

TIGER on Yelp uses the best of 18 epochs, followed by 3 epochs at a lower learning rate. SEATER has width 64 with one encoder and one
decoder layer, and EAGER has width 128 with one encoder layer and two decoders of 4
layers. Both read the last 20 items of a history, as in the original code. LETTER differs from the original in the width of its
code vectors (128 instead of 32), and P5-CID splits large clusters into a fixed number of parts. Except for TIGER, SEATER and
EAGER, the backbones use the same optimizer settings as the second head (half the learning rate in the last stage of ETEGRec). The epochs are fewer than in some of the
original papers, because one epoch here has many more updates.

\paragraph{Codebooks.} The classes are chosen on histories that did not build the tree. For Sports and Yelp these are 3,000 further histories. For
Toys, where predictions for only 10,000 histories were stored, a tree of 7,000 is checked on the other 3,000, and the final tree uses all
10,000. Table~\ref{tab:info} uses the tree of 7,000 there. The names of the groups use item vectors of the backbone: the sum of its own code embeddings, the item's own vector for
SEATER, and for TIGER the text vectors from which its IDs are built. With its code embeddings instead, TIGER is 1.0\% worse at 90\% takedown on Yelp
and not significantly different in the other three settings. The groups of SEATER and EAGER are very small, at most 1.5 items on average on Sports and Toys, so the table decides little there and the
head almost everything.

\paragraph{Training of the second head.} AdamW, learning rate $2 \cdot 10^{-3}$ with 1,000 warm-up steps and cosine decay, weight
decay 0.035, dropout 0.1, batch size 1,024, 10 epochs. The last epoch is used.

\paragraph{Training of the EAGER decoders.} Each decoder gets its own codebook by the rules of \S\ref{sec:codebook}. EAGER has one vector for every
node of its tree and no codes that are shared between classes, so the names of the groups have no effect. The two new decoders start from the
existing ones, and a class or a group starts from the mean vector of its items. They are trained for 3 epochs with learning rate $10^{-3}$, no weight
decay, dropout 0.3 in the decoder and 0.2 on the encoder states, and a running average of the weights (0.999). The stopping point is chosen every
half epoch by validation Recall@10 and NDCG@10, as EAGER chooses its own epoch by validation accuracy. We had selected this recipe among four
variants on the validation purchases of Sports, for an earlier version of our codebook, and use it unchanged. In that version the groups came from
KL $k$-means with 256 classes and 19,000 to 32,000 groups, and the last digit was trained as an additional signal. Its Recall@10 does not
differ significantly from the final method on Yelp. It is 5\% higher on Sports at 50\% takedown and 5--13\% lower on Toys in three settings. A
still earlier version that was stopped by log-loss was 4--8\% below blocking on the Sports test data without a filter and under random takedowns.

\paragraph{Tables.} The table holds the purchase counts of the training data. The exceptions are the limits, the text codebook of TIGER in
Tables~\ref{tab:ablation}, \ref{tab:ownids} and~\ref{tab:ownabs}, and the last row of Table~\ref{tab:ablation}. The first two use the mean prediction of the
head itself. For the text codebook this is 1--2\% better on Sports than purchase counts.

\paragraph{Item-Supported Decoding.} The statistics ranker, the fusion constant of 60, the list of 50 items and the 10 most recent items follow the
paper~\cite{wang2026isd}. The statistics use the training purchases only. Two items count as consumed together when they are at most 10 positions apart (chosen over 5 on
validation purchases, together with the rule that popular items fill the list if fewer than 50 have any evidence). Items the user has already bought are never in the
list. SASRec has two layers of width 128 and reads the last 50 items. It is trained with cross-entropy over the whole catalog on the training purchases, and its
epoch is chosen by validation NDCG@10. The beam widths are ours, 20 and 50, instead of 50 for all lists.

\paragraph{Filters.} The random filters are drawn once per request with a fixed seed and are identical for all methods.
Popularity for the \emph{Hot} filter is the number of purchases in the training data.

\end{document}